\documentclass[11pt,a4paper]{article}
\usepackage{jheppub}
\makeatletter
\renewcommand{\@fpheader}{}
\makeatother
\usepackage{mathrsfs}
\usepackage{amsmath,amssymb,amsfonts,mathtools}
\usepackage{booktabs}
\usepackage{enumitem}
\usepackage{xcolor}
\usepackage{tikz}
\usepackage{graphicx}
\usepackage{cleveref}
\usepackage{slashed}

\hypersetup{pdftitle={Worldsheet Factorisation and String Scattering in AdS},
            pdfauthor={Luis F. Alday}}
\numberwithin{equation}{section}

\newcommand{\bea}{\begin{equation}\begin{aligned}}
\newcommand{\eea}[1]{\label{#1}\end{aligned}\end{equation}}
\newcommand{\beq}{\begin{equation}}
\newcommand{\eeq}{\end{equation}}

\title{Worldsheet Factorisation and String Scattering in AdS}
\author{Luis F. Alday}
\affiliation{Mathematical Institute, University of Oxford,
Woodstock Road, Oxford, OX2 6GG, UK}
\emailAdd{luis.alday@maths.ox.ac.uk}

\abstract{We propose a new organisation of the curvature expansion of the $AdS$ Virasoro-Shapiro amplitude. Central to our proposal is a bosonic worldsheet model which can be solved recursively and which we argue captures the highest transcendental weights of the full superstring integrand. The resulting factorisation reduces the maximal transcendental weight to be bootstrapped at order $k$ from $3k$ to $2k$. We exploit this simplification to determine the third curvature correction to the $AdS$ Virasoro-Shapiro amplitude on $AdS_5 \times S^5$. The result passes highly non-trivial checks against integrability data and yields analytic predictions for the structure constants of the leading Regge trajectory at arbitrary spin, as well as a conjecture for the spectrum of the first subleading trajectory. Finally, we uncover a connection between degeneration limits of the worldsheet and non-perturbative effects in the curvature expansion, which first become relevant at precisely this order.}

\begin{document}
\maketitle

\section{Introduction and summary of the results}

How does the curvature of spacetime affect the scattering of strings? While the computation of scattering amplitudes
in flat space is one of the earliest successes of string theory, extending these computations to curved backgrounds
remains a fundamental challenge. A particularly interesting setting is provided by Anti-de Sitter (AdS) space, where
the holographic principle relates the scattering of strings to correlation functions in a strongly coupled quantum field
theory. This correspondence can be exploited in both directions. On the one hand, it provides a powerful framework
for computing string amplitudes in curved spacetime. On the other hand, understanding how strings propagate
and interact in curved backgrounds can lead to remarkably precise predictions for strongly coupled quantum field theories.

\begin{figure}[t]
    \centering
    \includegraphics[width=\textwidth]{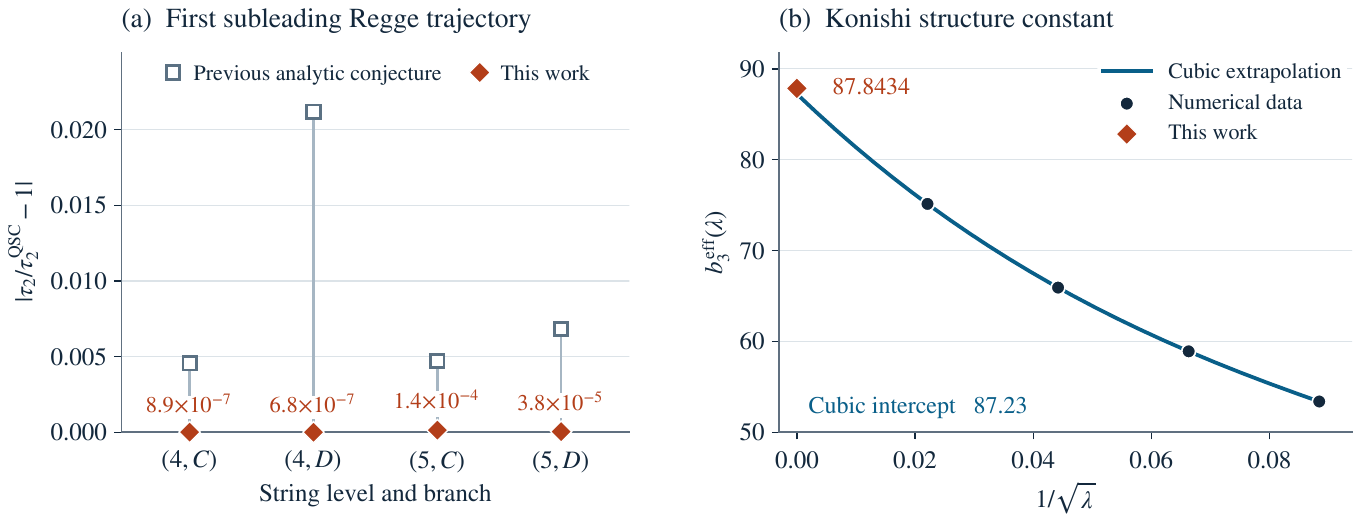}
   \caption{\textbf{Comparison with integrability.}
\textit{Left:} Relative deviations of our predictions for
the anomalous dimensions on the first subleading Regge
trajectory and the earlier conjecture of~\cite{Julius:2024ewf}
from the numerical QSC results therein.
\textit{Right:} Strong-coupling extrapolation of the
Konishi structure constant data of~\cite{Ekhammar:2026sli},
after subtracting the first two curvature corrections
and rescaling by $\lambda^{3/2}$.}
    \label{fig:integrability}
\end{figure}

The main character of this paper is the AdS Virasoro-Shapiro Amplitude $A(S,T)$. It is the tree-level amplitude for the scattering of four gravitons in string theory on backgrounds of the type $AdS_{d+1} \times M$. By the $AdS/CFT$ duality, it is defined in terms of the boundary correlator of stress tensors in the corresponding holographic theory, via two integral transforms \cite{Penedones:2010ue,Alday:2023mvu}. In flat-space a textbook computation of this amplitude leads to a worldsheet representation as an integral over the four-punctured sphere
\begin{equation}
A^{(0)}(S,T) =K(\epsilon_i,p_i)\frac{1}{U^2} \int \frac{d^2 z}{\pi} \frac{|z|^{-2S}|1-z|^{-2T}}{|z|^2|1-z|^2},
\end{equation}
where the prefactor $K(\epsilon_i,p_i)$ encodes the dependence on the polarisations of the external gravitons and $S,T$ denote the Mandelstam variables. Up to very recently, progress in $AdS$ has been indirect and has been made possible by combining $AdS/CFT$  with ideas from number theory, in particular the remarkable single-valuedness properties of closed string amplitudes in flat space\footnote{Originally, single-valuedness was actually implemented on $AdS$ before the worldsheet representation, see \cite{Alday:2022uxp,Alday:2022xwz}. } \cite{Stieberger:2013wea,Stieberger:2014hba,Schlotterer:2018zce,Brown:2019wna}, together with  data from integrability \cite{Basso:2011rs,Gromov:2014bva,Ekhammar:2024rfj} and localisation computations \cite{Binder:2019jwn,Chester:2020dja}. The $AdS$ amplitude has been computed in a curvature expansion around flat space in a variety of backgrounds with pure RR-fluxes \cite{Alday:2023jdk,Alday:2023mvu,Fardelli:2023fyq,Wang:2025pjo,Chester:2024esn,Chester:2024wnb,Jiang:2025oar}. In all these examples curvature corrections admit the same integral representation as in flat space, with the extra insertion of special - single valued - functions. For the case of $AdS_5 \times S^5$
\begin{equation}
A(S,T) =\frac{1}{U^2} \int \frac{d^2 z}{\pi} \frac{|z|^{-2S}|1-z|^{-2T}}{|z|^2|1-z|^2} \left(1+\frac{\alpha'}{R^2}G^{(1)}(S,T;z) +\left(\frac{\alpha'}{R^2}\right)^2 G^{(2)}(S,T;z)+\cdots  \right)
\end{equation}
where from now on we consider the reduced amplitude, with the kinematic prefactor stripped off. At each order in the curvature expansion the transcendental degree of the integrands $G^{(k)}(S,T;z)$ grows by three, and their respective length/complexity grows exponentially very fast. Until very recently, worldsheet methods for the computation of amplitudes on $AdS_{d+1} \times M$ in the presence of RR-brackgrounds were unavailable. This is now changing. On one hand, on the RNS formalism $RR$-fluxes can be treated perturbatively using string field theory, see for example \cite{Cho:2026kue}. On the other hand, the pure spinor formalism  \cite{Berkovits:2000fe,Berkovits:2001ue}, known to provide a covariant description of strings on $AdS_{d+1} \times M$ in the presence of RR-brackgrounds has now been turned into a framework for computing scattering amplitudes \cite{Alday:2026xfe}. Recently, the worldsheet representation for the $AdS$ Virasoro-Shapiro amplitude was derived directly from the pure spinor formalism\footnote{The computation does not depend so much on the details of the pure spinor formalism, but relies on the existence of vertex operators and a measure, with well defined expansions around flat space. In \cite{Alday:2026pij} it was shown that pure spinors provides such a description. For the case of vertex operators this required choosing a special BRST representative.} \cite{Alday:2026pij}. This computation elucidated the emergence of the Koba–Nielsen factor, the appearance of single-valued multiple polylogarithms and the role of the Borel transform in the definition of AdS amplitudes. Furthermore, the contribution of maximal transcendental weight was computed to all orders in the curvature expansion and for arbitrary multiplicity. In the present work we go beyond maximal transcendentality. Our starting point is a simple bosonic worldsheet model which captures a much larger class of contributions to the full superstring amplitude, while retaining the remarkable simplicity of the construction in \cite{Alday:2026pij}. The bosonic model is a truncation of the full superstring theory on $AdS_5 \times S^5$ and as such not consistent quantum mechanically. On the other hand, it is fully tractable and most remarkably, it can be argued to capture the top transcendental layers of the full $AdS$ Virasoro-Shapiro amplitude at each order in the curvature expansion. More precisely, we propose the integrand for the $AdS$ Virasoro-Shapiro amplitude admits the factorised representation   
\begin{equation}
A(S,T) =\frac{1}{U^2} \int \frac{d^2 z }{\pi}\frac{|z|^{-2S}|1-z|^{-2T}}{ |z|^2|1-z|^2}e^{g{\cal W}_3+ g^2 {\cal W}_5+\cdots} \left(1+g {\cal R}^{(1)} +g^2 {\cal R}^{(2)}+g^3 {\cal R}^{(3)}+\cdots  \right)
\label{factorisation}
\end{equation}
with $g=\frac{\alpha'}{R^2}$ the expansion parameter and ${\cal W}_{k}$ is a universal contribution of transcendental weight $k$, which can be computed exactly from our bosonic model. The functions ${\cal R}^{(k)}$ encode the details of the particular theory under consideration. The important point is that ${\cal R}^{(k)}$ has transcendental weight up to $2k$. This lowers significantly the number of terms to be bootstrapped/computed at a given order in the curvature expansion. With this idea, in the second half of the paper we bootstrap ${\cal R}^{(3)}$. Imposing the factorised structure \ref{factorisation}, together with a set
of physical constraints to be described below, we are able to fully determine the third curvature correction to the AdS Virasoro-Shapiro amplitude. The resulting amplitude leads to several new analytical predictions for both scaling dimensions and structure constants in planar $\mathcal{N}=4$ SYM, which we can test against independent results from integrability. For instance, at string level four, our conjecture for the anomalous dimensions of operators in the first subleading Regge trajectory gives
\[
\underbrace{(11.613785,\;9.302881)}_{\text{Our prediction}}
\qquad \text{vs.} \qquad
\underbrace{(11.613775,\;9.302875)}_{\text{Numerical QSC}}\,,
\]
in remarkable agreement with the numerical results of~ \cite{Julius:2024ewf}. In addition, our predicted analytical result for the structure constant of the Konishi operator to order $\lambda^{-3/2}$ is in excellent agreement with the value obtained by extrapolating the recent numerical integrability results of~\cite{Ekhammar:2026sli}. These comparisons are illustrated in figure~\ref{fig:integrability}. We stress that neither of these numerical results was used
as an input in our bootstrap.

At third order in the curvature expansion, an interesting new phenomenon arises. Consistency with the supergravity limit reveals the presence of non-perturbative contributions to the AdS amplitude, which give rise to distributional terms involving delta functions upon expansion around flat space. From the worldsheet perspective, we argue that these contributions originate from degeneration regions where  $\frac{\alpha'}{R^2} \log|z|^2 \sim 1$ so that the curvature expansion of the integrand ceases to be valid. We propose a differential equation governing the worldsheet integrand in this regime, which we verify through third order in the curvature expansion. Remarkably, assuming its validity to all orders, together with appropriate boundary conditions, we recover the full supergravity amplitude, including its non-perturbative contributions. This paper is organised as follows. In section \ref{bosonicmodel} the bosonic model is introduced and it is shown how to define and compute $G_{bos}(S,T;z)$.  In section \ref{R3bootstrap} the full AdS Virasoro-Shapiro amplitude is considered and the factorised structure for the integrand is presented. This structure is then exploited to bootstrap the third curvature correction. The resulting amplitude is shown to pass highly non-trivial checks and to agree remarkably well with available numerical integrability results. In section \ref{nonpert} we show that consistency with the supergravity limit leads to non-perturbative terms for the amplitude, and show how these arise from the worldsheet. We then close with some discussion. The two appendices discuss the relevant integral transforms to pass from a correlator to an $AdS$ amplitude, and the recursive solution for the functions ${\cal W}_n$. 

\section{The bosonic worldsheet model}
\label{bosonicmodel}

Consider the bosonic model given by the action
\begin{equation}
S_{bos} = \frac{1}{\pi \alpha'} \int d^2 u \partial X \cdot \bar \partial X,~~~~X^2=-R^2
\end{equation}
At a fixed bulk point $X \in AdS_{d+1}$ we expand in tangent coordinates $\xi(u)$ with
\begin{equation}
X(u) = X \sqrt{1+g \xi(u)^2}+\sqrt{\alpha'} \xi(u),~~~ X(u) = X+\sqrt{\alpha'} \xi(u)+\cdots
\label{normalcoord}
\end{equation}
Here $g=\frac{\alpha'}{R^2}$ is the coupling constant of the model. The parametrisation is such that $X(u)^2=-R^2$ and $\xi(u) \cdot X=0$. The action takes the form $S_{bos}=S_0 +S_I$ with 
\begin{equation}
S_0 = \frac{1}{\pi} \int d^2u \partial \xi \cdot \bar \partial \xi,~~~S_I = -\frac{g}{\pi} \int d^2 u \frac{(\xi \cdot \partial \xi)(\xi \cdot \bar \partial \xi)}{1+g \xi^2}.
\label{actions}
\end{equation}
The constraint $\xi(u) \cdot X=0$ together with the zeroth order action fix the OPE at leading order
\begin{equation}
\langle \xi^A(u) \xi^B(v) \rangle = -\frac{\Pi^{AB}}{2} \log |u-v|^2,~~~\Pi^{AB}=\eta^{AB}+ \frac{X^A X^B}{R^2}.
\end{equation}
This OPE receives quantum corrections. These can be computed within our model, but they will not be important for our purposes. In this bosonic model we consider the vertex operators
\begin{equation}
V_P(z) = \frac{\Gamma(\Delta)}{(-2 P \cdot X(z))^\Delta} = \int_0^\infty \frac{d t}{t} t^\Delta e^{2 t P \cdot X(z)}, 
\end{equation}
where  $\Delta$ is a fixed dimension and $P$ is a point in the boundary of $AdS_{d+1}$, such that $P^2=0$ and $P \simeq \lambda P$. We then consider the corresponding integrand boundary correlator
\begin{equation}
\Phi(P_1,\cdots,P_n)=\int_{AdS} dX \langle :V_{P_1}(z_1): \cdots :V_{P_n}(z_n): \rangle,
\end{equation}
from which we construct the AdS amplitude via the Mellin and Borel transforms, as described in appendix \ref{app:transforms}. The OPE we need to compute is hence the following
\begin{equation}
L(p;z) = \langle e^{-:S_I:} \prod_{i=1}^n  :e^{p_i \cdot X(z_i)}: \rangle,
\label{layerpre}
\end{equation}
with $p_i = 2 t_i P_i$ and $p,z$ denote the set of $p_i$ and insertion worldsheet points $z_i$. The construction can be general, but in the present paper we focus in the case of four punctures at $(z_1,z_2,z_3,z_4) = (0,z,1,\infty)$. The computation is tedious but in principle straightforward. We plug (\ref{normalcoord}) and (\ref{actions}) into (\ref{layerpre}), expand in powers of $g$, and perform all the possible Wick contractions order by order. The interaction vertex leads to worldsheet integrals, which exactly coincide with the type of single-valued integrals studied \cite{Vanhove:2018elu} and can be solved in terms of Single-valued multiple polylogarithms (SVMPLs) with letters $0,1$. For example, two integrals that appear at order $g$ and $g^2$ are respectively
\begin{align}
\int \frac{d^2u}{\pi}
\frac{\log|1-z/u|^2\log|u|^2}{(u-1)\bar u}
&={\cal L}_{100}(z),\\
\int \frac{d^2u\,d^2v}{\pi^2}
\frac{\log|1-z/u|^2\log|1-u/v|^2\log|v|^2}
{(u-1)\bar u\,(v-1)\bar v}
&={\cal L}_{11000}(z),
\end{align}
These identities can be readily
verified by acting with $\partial_z\partial_{\bar z}$ on
both sides. These examples show how successive
worldsheet integrations increase the transcendental
weight by two. Once this is done, we translate to the AdS-Amplitude space, via the transforms described appendix \ref{app:transforms}. This leads to 
\begin{equation}
L(p;z) \to |z|^{-2S}|1-z|^{-2T} G_{bos}(S,T;z)
\end{equation}
This can be computed order by order in $g$. We use a regularisation prescription consistent with crossing symmetry so that\footnote{More precisely, we keep all four punctures at finite locations
and measure all squared distances, including those entering
the local subtractions, in units of the geometric mean
$D_*^2=(\prod_{i<j}|z_i-z_j|^2)^{1/6}$. For $(z_1,z_2,z_3,z_4)=(0,z,1,\Lambda)$ we retain
the constant term in $\log(|\Lambda|^2/D_*^2)$
as $\Lambda\to\infty$..} 
\begin{equation}
G_{bos}(S,T;z)=G_{bos}(T,S;1-z)=G_{bos}(U,T;1/z).
\end{equation}
For example, at leading order we obtain
\begin{eqnarray}
G^{(1)}_{bos}(S,T;z)={\cal W}_3(S,T;z)
+ \frac{d-4\Delta}{12} \left(S {\cal L}_0^2+ T {\cal L}_1^2+2 U  {\cal L}_0 {\cal L}_1\right) 
\end{eqnarray}
with $ {\cal L}_0=\log|z|^2,  {\cal L}_1=\log|1-z|^2$ the two single-valued polylogs with weight one. Here $ {\cal W}_3(S,T;z) $ denotes the contribution of highest transcendental weight, three in this case, and is given below. In appendix \ref{app:saddle} we show how to compute, using a saddle point approximation, the contribution of highest transcendental weight $2k+1$ to the logarithm of $G_{bos}$ at each order $g^k$. We find it convenient to write 
\begin{equation}
G^{saddle}_{bos}(S,T;z)= e^{g {\cal W}_3(S,T;z) +g^2 {\cal W}_5(S,T;z)   +\cdots}.
\end{equation}
For example
\begin{equation}
\begin{aligned}
\mathcal W_3(S,T;z)={}&
S^2\left[
\mathcal L_{000}
-\frac12\bigl(\mathcal L_{001}+\mathcal L_{100}\bigr)
\right]+T^2\left[
\mathcal L_{111}
-\frac12\bigl(\mathcal L_{011}+\mathcal L_{110}\bigr)
\right]\\
&+SU\,\mathcal L_{010}
+TU\,\mathcal L_{101}
+2S^2\zeta(3),
\end{aligned}
\end{equation}
with $S+T+U=0$. The explicit expressions for $\mathcal W_3,\mathcal W_5,\mathcal W_7$ in terms of single-valued multiple polylogarithms are provided in the ancillary Mathematica file
\texttt{AdSVS.wl} accompanying this paper. These satisfy the crossing relations
\begin{eqnarray}
{\cal W}_k(S,T;z) ={\cal W}_k(T,S;1-z)={\cal W}_k(U,T;1/z)
\end{eqnarray}
We see that the quantities ${\cal W}_k(S,T;z)$ are independent of $\Delta,d$ and also the regularisation prescription we use. We have also checked that other details of the full model, such as any prefactor corrections to the vertex operator - for example those present for the pure spinor superstring on $AdS_5 \times S^5$ - the fermionic, ghost and $M$ part of the action, and quantum worldsheet corrections to OPEs\footnote{For example, one could consider quantum worldsheet corrections to the OPE so that $\langle \xi^A(u) \xi^B(v) \rangle = -\frac{\Pi^{AB}}{2} \log |u-v|^2\left(1+ \kappa \, g \log |u-v|^2+\cdots \right)$, either in our bosonic model or in the full model along the lines of \cite{Bedoya:2010av}. None of this would affect the universal leading transcendental piece.} (in each case to the best of our very limited abilities!) enter only at lower transcendental weight. We therefore conjecture that these contributions are universal.   

\section{The third-order worldsheet bootstrap}
\label{R3bootstrap}

\subsection{The AdS VS amplitude}

Let us start by defining precisely the AdS VS amplitude \cite{Alday:2023mvu}. We focus in the standard case of strings on $AdS_5 \times S^5$, where the corresponding dual theory is ${\cal N}=4$ SYM. The main motivation for this is the wealth of integrability data available in this case. We consider the four point function of the half-BPS operators of protected dimension two. Each half-BPS operator is parametrised by a point in the boundary of $AdS$ and a null polarisation vector ${\cal O}(x,y)$. We use embedding vectors such that $x \cdot x=y \cdot y=0$ and $x_{ij}^2 = x_i \cdot x_j,y_{ij}^2 = y_i \cdot y_j$. The four-point correlator is given by
\begin{equation}
\langle {\cal O}(x_1,y_1) \cdots {\cal O}(x_4,y_4)  \rangle = \frac{y_{12}^4 y_{34}^4}{x_{12}^4 x_{34}^4} {\cal G}(w;\sigma,\tau)
\end{equation}
where $w$ encodes the space-time cross-ratios in a complex notation
\begin{equation}
|w|^2= \frac{x_{12}^2 x_{34}^2}{x_{13}^2 x_{24}^2},~~~|1-w|^2 = \frac{x_{14}^2 x_{23}^2}{x_{13}^2 x_{24}^2},~~~\sigma = \frac{y_{13}^2 y_{24}^2}{y_{12}^2 y_{34}^2},~~~\tau = \frac{y_{14}^2 y_{23}^2}{y_{12}^2 y_{34}^2}.
\end{equation}
The superconformal Ward identities can be solved by \cite{Eden:2000bk}
\begin{equation}
{\cal G}(w;\sigma,\tau) = {\cal G}_{free}(w;\sigma,\tau) + R(w;\sigma,\tau) {\cal T}(w)
\end{equation}
with ${\cal G}_{free}(w;\sigma,\tau)$ the free correlator and $R(w;\sigma,\tau)$ a simple polynomial prefactor. The non-trivial dynamical dependence is given by the reduced correlator ${\cal T}(w)$, which satisfies the crossing relations
\begin{equation}
{\cal T}(w) = {\cal T}(1/w) = \frac{1}{|1-w|^4} {\cal T}(w/(w-1)).
\end{equation}
Given the reduced correlator we define the Mellin amplitude $M(s,t)$ via a Mellin transform
\begin{equation}
{\cal T}(w) = \int_{-i \infty}^{i \infty} \frac{ds dt}{(4\pi i)^2}|w|^{s+4/3}|1-w|^{t-8/3} \Gamma\left(\frac{4}{3}-\frac{s}{2} \right)^2 \Gamma\left(\frac{4}{3}-\frac{t}{2} \right)^2 \Gamma\left(\frac{4}{3}-\frac{u}{2} \right)^2 M(s,t)
\end{equation}
where $s+t+u=0$. Finally, given the Mellin amplitude $M(s,t)$ we define the $AdS$ Amplitude $A(S,T)$, via the Borel transform
\begin{equation}
M(s,t)= \frac{g^3}{2} \int_0^\infty d\beta e^{-\beta} \beta^5 A\left(\frac{g \beta s}{2},\frac{g \beta t}{2} \right)
\label{Borel}
\end{equation}
where recall $g=\frac{\alpha'}{R^2}$ is our expansion parameter. In \cite{Alday:2023mvu} the amplitude $A(S,T)$ was computed in a curvature expansion around flat space, to second order. The solution admits a worldsheet representation 
\begin{equation}
A(S,T) =\frac{1}{U^2} \int \frac{d^2 z}{\pi} \frac{|z|^{-2S}|1-z|^{-2T}}{|z|^2|1-z|^2} \left( 1+g  G^{(1)}(S,T;z)+g^2 G^{(2)}(S,T;z)+ \cdots \right).
\end{equation}
The integrands $G^{(k)}(S,T;z)$ involve SVMPLs of up to weight $3k$. We find it convenient to work in a representation where
\begin{eqnarray}
G^{(k)}(S,T;z) = \frac{1}{U^k} \sum_{|w|+|w'| \leq 3k} P_{k,w,w'}^{|w|+|w'|}(S,T) \zeta_w {\cal L}_{w'}(z)  
\end{eqnarray}
with $P_{k,w}^{m}(S,T)$ homogenous polynomials of degree $m$, $\zeta_w$ a single-valued zeta value of weight $w$ and ${\cal L}_{w'}(z)$ SVMPLs of weight $|w'|$ with letters $0,1$. At each weight we choose a complete basis that spans symmetric functions under $z \leftrightarrow \bar z$ (also called real), as anti-symmetric combinations are annihilated by the integral. This representation can be shown to be equivalent to the original representation in \cite{Alday:2023mvu} upon using integration by parts. 

\subsection{Factorisation and bootstrap}

In this paper we propose a more refined structure for the integrand
\begin{equation}
A(S,T) =\frac{1}{U^2} \int \frac{d^2 z}{\pi} \frac{|z|^{-2S}|1-z|^{-2T}}{|z|^2|1-z|^2}e^{ g {\cal W}_3+g^2 {\cal W}_5+\cdots} \left(1+g  {\cal R}^{(1)}+g^2  {\cal R}^{(2)}+g^3  {\cal R}^{(3)}+\cdots \right),
\label{factorised}
\end{equation}
with ${\cal W}_{3,5,\cdots}$ computed by the bosonic model. The claim is that
\begin{eqnarray}
{\cal R}^{(k)}(S,T;z) =\frac{1}{U^k} \sum_{|w|+|w'| \leq 2k}{\cal P}_{k,w,w'}^{|w|+|w'|}(S,T) \zeta_w {\cal L}_{w'}(z)
\label{ansatz}
\end{eqnarray}
so that the total weight goes only up to $2k$. Also here we choose a basis of real functions. The ${\cal W}_{k}$ are real by construction. Crucially the explicit results of \cite{Alday:2023mvu} to second order in the curvature expansion are consistent with this factorisation! This is highly non-trivial and in particular implies
\begin{equation}
 G^{(2)}= {\cal W}_5 +{\cal W}_3 G^{(1)}-   \frac{1}{2}\left( {\cal W}_3\right)^2 + \text{weight four and lower}
\end{equation}
We will now use this structure to bootstrap $ {\cal R}^{(3)}(S,T;z)$. The idea is simple. Plug a general ansatz of the form (\ref{ansatz}) for $k=3$ into (\ref{factorised}). Up to sixth order the single-valued zeta values are $\zeta_w \in \{1,\zeta_3,\zeta_5,\zeta_3^2 \}$. The starting ansatz has 561 coefficients, where only symmetric combinations under $z \leftrightarrow \bar z$ are used. We then impose the following constraints.
\begin{itemize}
\item Full crossing symmetry under exchange of $S,T,U$. The symmetry under exchange $S \leftrightarrow T$ is very easy to implement, as it acts on the integrand point by point
\begin{equation}
G^{(3)}(S,T;z) = G^{(3)}(T,S;1-z)
\end{equation}
This leaves 285 coefficients. The second one, is more subtle, but also more powerful. We require
\begin{equation}
\frac{G^{(3)}(S,T;z)}{U^2} \simeq \frac{|z|^2}{S^2} G^{(3)}(U,T;1/z)
\end{equation}
where $\simeq$ denotes up to integration by parts. This condition leaves 45 free coefficients. 
\item Structure of massive poles. The amplitude $A(S,T)$ has a very rigid structure of massive poles. This structure is determined by the exchange amplitude $A^{ex.}_{n,\ell}(S,T)$. In the correlator language, this corresponds to the exchange of an operator of large dimension $\Delta_{ex} = 2 \sqrt{n} \lambda^{1/4}+\cdots$ and spin $\ell$, plus all it's descendants. Here $\lambda=1/g^2$ is the usual t' Hooft coupling. The schematic form is
\begin{equation}
A^{ex.}_{n,\ell}(S,T) =\sum_{k=0} g^k \sum_{p=1}^{3k+1} \frac{P^{(k)}_{\ell,p}\left(T,\mu(g) \right)}{(S-\mu(g))^p} +\text{regular},
\end{equation}
here $\mu(g)=n+g \mu_1+ g^2 \mu_2+\cdots$ is the effective mass parameter and $P^{(k)}_{\ell,p}\left(T,\mu(g) \right)$ are computable polynomials in $T$ of degree $\ell$. This leads to the following structure of poles for the exchange amplitude
\begin{equation}
A^{ex.}_{n,\ell}(S,T) =\frac{R_1^{(0)}(T)}{S-n}+ g \sum_{p=1}^4 \frac{R_p^{(1)}(T)}{(S-n)^p}+ g^2 \sum_{p=1}^7 \frac{R_p^{(2)}(T)}{(S-n)^p}+\cdots
\end{equation}
The three important properties are that the residues are polynomial with $deg_T R_p^{(k)} \leq \ell \leq 2n-2$; the maximum pole order is $3k+1$, guaranteed by our ansatz, and at order $g^3$, poles of order $5,6,\cdots,10$ are already determined by lower-order averaged OPE data. New averaged spectral information first appears in the four-order pole. Requiring this structure brings down the number of coefficients from 45 to 25. 
\item Dimensions of the leading Regge trajectory from integrability. Operators in the leading Regge trajectory, with spin $\ell=2n-2$ are particularly useful, because they are non-degenerate. Their dimensions are known to the order relevant for us \cite{Ekhammar:2024rfj}
\begingroup
\small
\medmuskip=3mu
\thickmuskip=4mu
\begin{equation}
\begin{aligned}
\frac{(\Delta_n+2)^2}{4}
={}&n\sqrt{\lambda}+\frac{3n^2-n+2}{2}
-\frac{3n}{8\sqrt{\lambda}}\big[2n^2+(8\zeta_3-1)n-5\big]\\
&+\frac{n}{16\lambda}\big[31n^3+(120\zeta_3+120\zeta_5-18)n^2
-(72\zeta_3+27)n+30\big]+O(\lambda^{-3/2})\,.
\label{dimRT}
\end{aligned}
\end{equation}
\endgroup
Together with the lower-order OPE data, the knowledge of these dimensions fixes the coefficient of $T^{2n-2}$ in 
the fourth, third and second order poles at $S=n$. This lowers the number of free coefficients from 25 to 8. 
\item Massless sector. $A^{(3)}(S,T)$ should not have massless poles. With the 8 free coefficients, the form of $A^{(3)}(S,T)$ around small $S,T$ is
\begin{equation}
A^{(3)}(S,T)= \frac{c_7}{(S T U)^2} + \frac{c_8 \zeta_3}{S T U}+\cdots
\end{equation}
so that setting this to zero imposes $c_7=c_8=0$ leaving us with six parameter. How to recover supergravity given this requirement is a very interesting question, and will be discussed in the following section. 
\item Localisation constraints. Supersymmetric localisation fixes the form of two integrated correlators as an exact function of the coupling constant \cite{Binder:2019jwn,Chester:2020dja}. This fixes certain combinations in the low energy expansion of $A^{(3)}(S,T)$. The relevant information is contained in the first two terms
\begin{equation}
A^{(3)}(S,T)= c_5 \zeta_3^2 + c_6 \zeta_3 \zeta_5 \frac{S^2+T^2+U^2}{2} + \cdots
\end{equation}
under the Borel transform these terms contribute to the Mellin amplitude
\begin{equation}
M(s,t) \supset \frac{60 c_5 \zeta_3^2}{\lambda^3} + \frac{315 c_6 \zeta_3 \zeta_5}{\lambda^4} \sigma_2
\end{equation}
comparing this to the expansion of the Mellin amplitude\footnote{Suppressing the overall $1/c$ and setting $u=-s-t$,
$\sigma_2=s^2+t^2+u^2$ and $\sigma_3=stu$, we find
\[
\resizebox{\linewidth}{!}{$\begin{aligned}
&M(s,t)=\frac{8}{(s-\tfrac23)(t-\tfrac23)(u-\tfrac23)}
+\frac{120\zeta_3}{\lambda^{3/2}}
+\frac{210\zeta_5}{\lambda^{5/2}}(3\sigma_2+7)
+\frac{140\zeta_3^2}{3\lambda^3}(108\sigma_3-99\sigma_2-320)\\[3pt]
&\quad+\frac{35(2592\sigma_2^2-77328\sigma_3+73638\sigma_2+178909)\zeta_7}
{16\lambda^{7/2}}
+\frac{10(11340\sigma_2\sigma_3-18333\sigma_2^2+468720\sigma_3
-372729\sigma_2-779968)\zeta_3\zeta_5}{\lambda^4}
+O(\lambda^{-9/2})\,.
\end{aligned}$}
\]
This corrects the $\lambda^{-4}$ term in eq.~(5.14) of \cite{Alday:2023mvu}.} we obtain
\begin{equation}
A^{(3)}(S,T)= -\frac{2240}{9} \zeta_3^2 -\frac{35498}{3} \zeta_3 \zeta_5 \frac{S^2+T^2+U^2}{2} + \cdots
\end{equation}
fixing two more coefficients, leaving a total of four.  
\end{itemize}
We have now a solution for $A^{(3)}(S,T)$ in terms of four free coefficients. The idea is to use positivity constraints and spectral QSC data from the subleading Regge trajectories to fix the remaining coefficients.

\subsection{Special constraints}

Let us start with the first subleading trajectory at zero spin. This corresponds to $n=2, \ell=0$. In this case, there are two scalar superconformal primaries in the singlet channel. Let us focus in the four-order pole at $S=2$. From the curvature corrections at previous orders we know
\begin{equation}
\langle f_0 \rangle_{2,0} =\frac{1}{4},~~~\langle f_0 \tau_2 \rangle_{2,0} =\sqrt{2},~~~ \langle f_0 \tau_2^2 \rangle_{2,0} =8
\end{equation}
where $f_0$ is the zeroth order squared OPE coefficient, and $\tau_2$ the anomalous dimension at order $\lambda^{-1/4}$, in the notation of \cite{Alday:2023mvu}. The brackets are there to remind us that this is a sum over degenerate operators (two in this case). These three equations imply
\begin{equation}
\langle f_0 \left(\tau_2-4 \sqrt{2} \right)^2 \rangle_{2,0} =0
\end{equation}
Since the squared OPE coefficients $f_0$ are nonnegative, every operator with nonzero leading OPE coefficient must satisfy
$\tau_2=4\sqrt{2}$. This implies all higher moments are fixed and in particular $ \langle f_0 \tau_2^3 \rangle_{2,0} =32 \sqrt{2}$. This gives one extra constraint for the fourth order pole at $S=2$, in addition to the constraint we got from the leading Regge trajectory, for the highest power of $T$. 

Second, let's analyse the case with $n=3,\ell=2$. In this case there are four superconformal primaries in the singlet representation. Define $X=\sqrt{3}\tau_2$. According to QSC integrability results \cite{Julius:2023hre} the proposed spectrum is $X=\{ 8,13,13,17\}$. Normalising averages by $f_0$, so that $\langle 1 \rangle_0=1 $ the first two curvature corrections give
\begin{equation}
\langle X \rangle_0 = \frac{283}{19},~~~\langle X^2 \rangle_0 = \frac{4291}{19}
\end{equation}
which leads to 
\begin{equation}
\langle (X-13)(X-17) \rangle_0 = 0,
\end{equation}
Positivity then implies that only states with $X=13,17$ contribute at leading order. From this we deduce $\langle X^3 \rangle_0=\frac{66187}{19}$. Which implies in the conventions of \cite{Alday:2023mvu} $\langle f_0 \tau_2^3 \rangle_{3,2} = \frac{198561\sqrt{3}}{1024}$. This gives another constraint, reducing the parameters to two. 

The next constraint we use is $n=3,\ell=0$, corresponding to the second subleading Regge trajectory. In this case there are six scalar superconformal primaries. The argument is almost identical to the previous one. Defining again $X=\sqrt{3}\tau_2$ the lower order curvature corrections imply
\begin{equation}
\langle X \rangle_0 = \frac{907}{53},~~~\langle X^2 \rangle_0 = \frac{16133}{53}
\end{equation}
which leads to 
\begin{equation}
\langle (X-11)(X-19) \rangle_0 = 0,
\end{equation}
In this case the proposed integrability spectrum is $X=\{1, \frac{31}{4},\frac{31}{4},10,11,19 \}$, see  \cite{Gromov:2023hzc,Julius:2023hre} . Positivity then forces only two of the six operators to contribute at leading order, and the cubic moment is again fixed. This gives another constraint. 

After these three constraints, we are left with only one free parameter. We return to $(n,\ell)=(2,0)$ for which there are two scalar superconformal primaries and we consider the third order pole. Calling the operators $A,B$ integrability results give $\tau_2^A=4\sqrt{2},\tau_2^B=\sqrt{2}$, which imply, given our analysis above $f_0^A=\frac{1}{4},f_0^B=0$. Furthermore, integrability \cite{Gromov:2023hzc} also leads to the proposal 
\begin{equation}
\tau_4^A=\frac{-\frac{75}{2}-24 \zeta_3}{2^{3/2}},~~~ \tau_4^B=\frac{\frac{9}{2}-24 \zeta_3}{2^{3/2}},
\end{equation}
 supported strongly by numerical evidence. Together with the first two curvature corrections, this leads to $f_2^A=2\zeta_3-\frac{387}{256},f_2^B=0$, so that the operator B is still decoupled at the next order. Using this information we obtain $\langle f_2 \tau_2^2+2 f_0 \tau_2 \tau_4\rangle_{2,0}=40 \zeta_3 - \frac{687}{8}$ which gives the final constraint, and fully fixes the answer! The explicit expressions ${\cal R}^{(1)},{\cal R}^{(2)},{\cal R}^{(3)}$ in terms of single-valued multiple
polylogarithms are provided in the ancillary Mathematica file
\texttt{AdSVS.wl} accompanying this paper.
 
 Having the third curvature correction $A^{(3)}(S,T)$ we can now consider it's low energy expansion for example. We obtain
\begin{equation}
\begin{aligned}
A^{(3)}(S,T)
={}&-\frac{2240}{9}\zeta_3^2
    -\frac{35498}{3}\zeta_3\zeta_5\,P\\
&-\left(\frac{10313765}{144}\zeta_9
    +\frac{109420}{9}\zeta_3^3\right)Q\\
&-\left(\frac{17705795}{144}\zeta_3\zeta_7
    +\frac{2057665}{36}\zeta_5^2\right)P^2\\
&-\left(\frac{118953293}{144}\zeta_{11}
    +\frac{3280390}{9}\zeta_3^2\zeta_5
    +\frac{4539}{4}\zeta^{\mathrm{sv}}(5,3,3)\right)PQ
    +\cdots .
\end{aligned}
\end{equation}
where $P=(S^2+T^2+U^2)/2$ and $Q=STU$, with $S+T+U=0$.

\subsection{Non-trivial checks and predictions}

Given we have used so much information to fix $A^{(3)}(S,T)$, a natural question is whether we can make any non-trivial checks of that answer. The answer is affirmative. Consider the first subleading Regge trajectory with $\ell=2n-4$. For $n \geq 4$ there are six superprimaries, with four distinct dimensions, which we call $A,B,C,D$, with multiplicities $1,1,2,2$  \cite{Julius:2024ewf} . For each of them we write
\begin{equation}
\Delta_i= 2 \sqrt{n} \lambda^{1/4}-2+\frac{\tau^i_{2}}{\lambda^{1/4}}+ \cdots,~~~ i=A,B,C,D
\end{equation}
For the analysis below, degenerate operators can be treated as the same operator. So effectively we have four operators $A,B,C,D$. Let us discuss a few cases and compare our results to integrability. 

\subsubsection*{Level four, spin four}

In  \cite{Julius:2024ewf}  the following values were found
\begin{equation}
\tau_2^A=29/2,~~~\tau_2^B=17/2,~~~\tau_2^C=11.613775,~~~\tau_2^D=9.302875,
\end{equation}
the first two values are proposed analytic expressions. The remaining two are numerical QSC results. From the first two curvature corrections  $A^{(1)}(S,T),A^{(2)}(S,T)$ of the $AdS$ Virasor-Shapiro amplitude, we can read off the following normalised averages. We obtain
\begin{equation}
\langle \tau_2 \rangle = \frac{113}{9},~~~\langle \tau_2^2 \rangle = \frac{34469}{216},
\end{equation}
While from the third curvature correction we get 
\begin{equation}
\langle \tau_2^3 \rangle = \frac{5323531}{2592}.
\end{equation}
This is the value we would like to test. The idea is the following. Denote by $\alpha^i_0$ the normalised squared OPE coefficient with which each operator couples, so that 
\begin{equation}
\sum \limits_{i=A,B,C,D} \alpha^i_0=1,~~~, \sum \limits_{i=A,B,C,D} \alpha^i_0 (\tau_2^i)^k = \langle \tau^k_2 \rangle
\end{equation}
Since $\alpha_0^i$ are non-negative, we obtain inequalities. From the values for the dimensions and the first two moments, we obtain the surprisingly small window
\begin{equation}
0.332393 < \alpha_0^A  < 0.333334
\end{equation}
These results suggest $\alpha_0^A =1/3,\alpha_0^B =0$ (for example, we get $\alpha_0^B \approx 6 \times 10^{-6}$),  together with $ \alpha_0^C \sim 0.657886, \alpha_0^D \sim 0.00877472$. For the third moment we then obtain $\langle \tau_2^3 \rangle \sim 2053.83$, which is extremely close to the value predicted by the third curvature correction!

\subsubsection*{Level five, spin six}
The analysis is identical to the previous case. In this case the anomalous dimensions are given by
\begin{equation}
\tau_2^A=19.677,~~~\tau_2^B=12.969~~~\tau_2^C=16.321,~~~\tau_2^D=13.714,
\end{equation}
while the first two moments from the first two curvature corrections to the AdS VS amplitude are given by
\begin{equation}
\langle \tau_2 \rangle = \frac{2188}{57\sqrt{5}},~~~\langle \tau_2^2 \rangle = \frac{253976}{855},
\end{equation}
Again the window is very small and positivity implies
\begin{equation}
5183.03 <\langle \tau_2^3 \rangle <5183.20.
\end{equation}
The value predicted by the third curvature correction is $\langle \tau_2^3 \rangle= \frac{29728252}{2565\sqrt{5}} \sim 5183.1885$, right inside a very small window! 

\subsubsection*{All spin conjecture}
Consider now a general level, in the subleading Regge trajectory $\ell=2n-4$,
with $n\geq 4$ and write
\begin{equation}
\Delta_i= 2 \sqrt{n} \lambda^{1/4}-2+\frac{\tau^i_{2}(n)}{\lambda^{1/4}}+ \cdots,~~~ i=A,B,C,D
\end{equation}
from the analysis of  \cite{Julius:2024ewf}  it follows
\begin{equation}
\tau_2^A(n) = \frac{3n^2+3n-2}{2\sqrt{n}},~~~\tau_2^B(n) = \frac{3n^2-3n-2}{2\sqrt{n}}
\end{equation}
On the other hand, from the three curvature corrections to the AdS Virasoro Shapiro amplitude we can compute the first three moments. We obtain
\begin{equation}
\left\langle \tau_2^k\right\rangle_0
=\frac{P_k(n)}{(6\sqrt{n})^k(2n^2+3n-8)},
\qquad k=1,2,3,
\end{equation}
with
\begin{equation}
\begin{aligned}
P_1(n)={}&18n^4+25n^3-57n^2+50n-72,\\
P_2(n)={}&162n^6+207n^5-376n^4+1227n^3
-2156n^2+1152n-648,\\
P_3(n)={}&1458n^8+1701n^7-2133n^6+20977n^5-39225n^4\\
&{}+31802n^3-27648n^2+13716n-5832.
\end{aligned}
\end{equation}
In the two examples above we saw the positivity windows were really small. Solving the equations numerically we see
it is reasonable to propose $\alpha^B_0=0$. Plugging this into the above examples, it seems we get $\alpha^A_0=\frac{3n}{2n^2+3n-8}$ with a very good approximation. Let us assume this is the case. We then get
 \begin{equation}
 \alpha_0^C+\alpha_0^D=\frac{2n^2-8}{2n^2+3n-8}
\end{equation}
together with the three equations for the three moments, this allows to solve for the dimensions! we find
 \begin{equation}
\tau_{2}^{C/D}(n) = \frac{18n^2-10n+3 \pm \sqrt{64 n^2-120 n+225}}{12 \sqrt{n}}.
\label{dimensionssub}
\end{equation}
A few comments are in order. In \cite{Julius:2024ewf}  a different conjecture was made for $\tau_{2}^{C/D}(n)$. In all cases where the $QSC$ offers (published) numerical results, our conjecture is closer. More importantly, their full conjecture for dimensions and squared OPE coefficients, is in contradiction with the third moment found in this paper. Let us compare  $\tau_{2}^{C/D}(n)$ in (\ref{dimensionssub}) to the numerical results of the QSC. We find\footnote{The numerical QSC results can be found in table 19, page 43 of \cite{Julius:2024ewf}. To translate to our conventions we use $\tau_2=\frac{j_1-\frac{1}{2}\ell(\ell+2)+2}{2\sqrt{}n},~~~\ell=2n-4$.}
\begin{align}
&\tau_{2,ours}^C(4)=11.613785,~~~\tau_{2,QSC}^C(4)=11.613775\\
&\tau_{2,ours}^D(4)=9.302881,~~~\tau_{2,QSC}^D(4)=9.302875\\
&\tau_{2,ours}^C(5)=16.323296,~~~\tau_{2,QSC}^C(5)=16.321060\\
&\tau_{2,ours}^D(5)=13.714550,~~~\tau_{2,QSC}^D(5)=13.714029
\end{align}
the agreement is remarkable.

\subsubsection{OPE coefficients for the leading Regge trajectory}

One of the most interesting results that can be extracted from the third curvature correction to the AdS Virasoro Shapiro amplitude is the OPE coefficient for operators in the leading Regge trajectory. For comparison with the literature we will write our results in the language of Basso and Georgoudis \cite{Basso:2025mca}.  At each string level $n\geq 1$ the leading Regge trajectory contains a single superconformal primary of spin $\ell=2n-2$ and dimension $\Delta_n$. Its $\mathrm{sl}(2)$ representative has
spin $J=\ell+2=2n$ and dimension $h=\Delta_n+2$. Following \cite{Basso:2025mca} we set
\begin{equation}
 x=\frac{h+J}{2},\qquad \tau=h-J=\Delta_n-\ell.
\end{equation}
The structure constant of
this representative with two half-BPS operators of dimension two can be written as
\begin{equation}
 \frac{C_{222}(J)}{C_{222}^{\mathrm{BPS}}}
 =\frac{\Gamma(x)^2\Gamma(x+2)\Gamma(2-\tau/2)}
 {2\lambda^{J/4}\Gamma(1+J/2)\sqrt{\Gamma(2x)\Gamma(2x-1)}}
 \,\mathcal D_{222}(J),
 \qquad C_{222}^{\mathrm{BPS}}=\frac{\sqrt{8}}{N_c}.
\end{equation}
where $\mathcal D_{222}(J)^2$ is essentially the coefficient of the highest power of $T$ in the simple pole at
$S=n$, which isolates the leading trajectory. More precisely 
\begin{equation}
   \,\underset{S=n}{\operatorname{Res}}\,A(S,T) =-\frac{1}{(n!)^2}  \mathcal D_{222}(2n)^2 T^{2n-2} +\cdots.
\end{equation}
$\mathcal D_{222}(J)^2=1$ at strong coupling, and its corrections can be computed from the curvature corrections $A^{(k)}(S,T)$. It is convenient to expand the logarithm of the reduced structure constant,
\begin{equation}
 \log\mathcal D_{222}(J)
 =\frac{L_1(J)}{\sqrt{\lambda}}+\frac{L_2(J)}{\lambda}
 +\frac{L_3(J)}{\lambda^{3/2}}+O(\lambda^{-2}).
\end{equation}
The first two curvature corrections reproduce the known result
\begin{equation}
\begin{aligned}
 L_1(J)&=\frac{5J}{8}+\frac{J^2}{16}(4\zeta_3-7),\\
 L_2(J)&=-\frac{J}{32}(13+24\zeta_3)
 +\frac{J^2}{64}(8\zeta_3-49)
 +\frac{J^3}{64}(25-12\zeta_3-12\zeta_5).
\end{aligned}
\end{equation}
The third curvature correction gives
\begin{equation}
\begin{aligned}
 L_3(J)={}&\frac{J}{16}(6\zeta_3-29)
 +\frac{J^2}{768}(131+648\zeta_3+576\zeta_5) +\frac{J^3}{768}(991-360\zeta_3+576\zeta_5+576\zeta_3^2)\\
 &+\frac{J^4}{1024}(-595+232\zeta_3+288\zeta_5+180\zeta_7).
\end{aligned}
\end{equation}
This is a prediction of our computation.  The coefficient of $J^4$ agrees with the classical string result of
\cite{Basso:2025mca}. It is interesting to compare our results to those of \cite{Ekhammar:2026sli}. For $J=2$, their reduced Konishi structure constant is related to ours by
\begin{equation}
\hat C_K^2 = \frac{(\Delta_K+2)^2\left((\Delta_K+2)^2-4\right)^2}{16 \lambda((\Delta_K+2)^2-1)}D_{222}(2)^2
\end{equation}
with $\Delta_K$ the dimension of Konishi, obtained from (\ref{dimRT}) by setting $n=1$. Plugging our result for $D_{222}(2)$ we then obtain
\begin{align}
\log \hat C_K^2 = \frac{\frac{5}{4}+2\zeta_3}{\sqrt{\lambda}}+\frac{\tfrac1{32}-11\zeta_3-3\zeta_5}{\lambda}
   +&\frac{b_3}{\lambda^{3/2}}+\cdots,\\
    b_3=&12\zeta_3^2+\frac{83}{4}\zeta_3+42\zeta_5
      +\frac{45}{8}\zeta_7-\frac{703}{192}
      \simeq 87.8434 \nonumber
\end{align}
The first two terms reproduce eq. (10) of \cite{Ekhammar:2026sli} for $p=2$. To test $b_3$ directly, we use their numerical data. We substract the first two terms at strong coupling from their numerical logarithm and multiply by $\lambda^{3/2}$. We then fit to find the strong coupling behaviour. For example, we can use their entries at $\sqrt{\lambda}/(4\pi)=3.6,1.8,1.2,0.9$. Extrapolating to $1/\sqrt{\lambda}=0$ with a line
through the first two points, a quadratic through the first three and
a cubic through all four gives $84.34$, $86.54$ and $87.23$,
respectively. The third one, is in excellent agreement with our prediction! see figure. 

\begin{figure}[t]
    \centering
    \includegraphics[width=\textwidth]{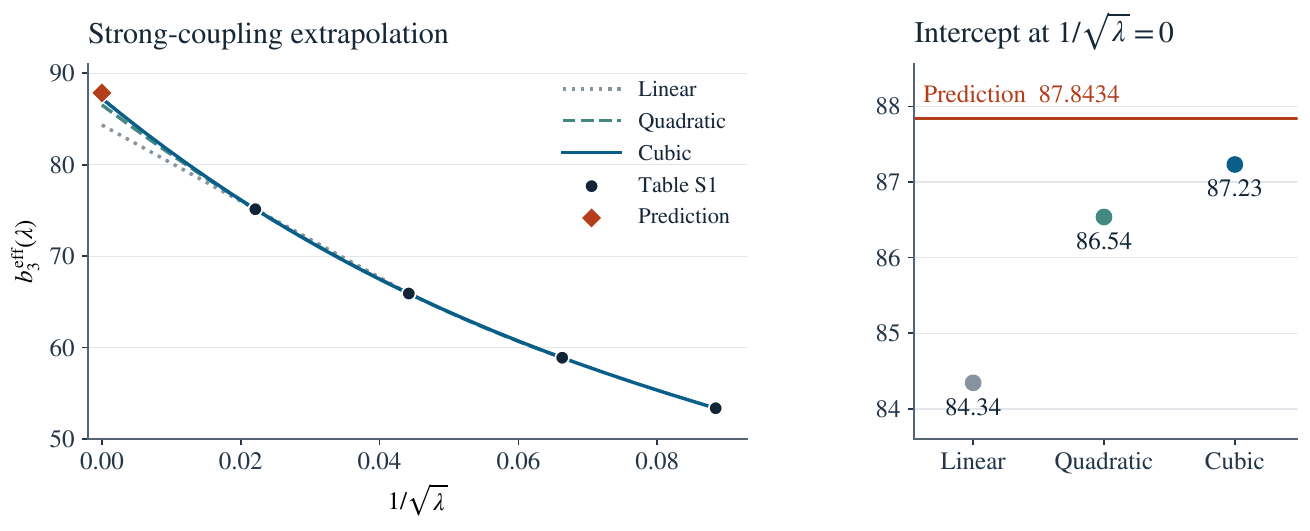}
    \caption{Comparison of our prediction for the Konishi structure
    constant with the numerical results of \cite{Ekhammar:2026sli}.
    The left panel shows the effective coefficient
    $b_3^{\rm eff}(\lambda)=\lambda^{3/2}
    \left(\log\widehat C_K^2-b_1/\sqrt{\lambda}-b_2/\lambda\right)$,
    together with linear, quadratic and cubic extrapolations to
    $1/\sqrt{\lambda}=0$.
    The right panel shows the corresponding extrapolated values,
    which approach our analytical prediction $b_3\simeq 87.8434$
    (shown in red) with increasing precision.
    The cubic extrapolation agrees with our prediction to within
    $0.7\%$.}
    \label{fig:KonishiOPE}
\end{figure}

\section{Non perturbative effects}

\label{nonpert}

Let us discuss a non-perturbative effect that appears at third order in the curvature expansion. Consider the Mellin supergravity amplitude \cite{Goncalves:2014ffa}
\begin{equation}
M_{sugra}(s,t) = \frac{8}{(s-\frac{2}{3})(t-\frac{2}{3})(u-\frac{2}{3})},
\end{equation}
with $s+t+u=0$. To find the corresponding $AdS$ amplitude we should solve for 
\begin{equation}
\int_0^\infty d\beta e^{-\beta} \beta^5 A_{sugra}(\beta \hat S, \beta \hat T)= \frac{2}{(\hat S-\frac{g}{3})(\hat T-\frac{g}{3})(\hat U-\frac{g}{3})}
\end{equation}
where we have set $(s,t,u)=2(\hat S,\hat T,\hat U)/g$. We can solve this exactly by
\begin{equation}
A_{sugra}(S,T) = A^{pert}_{sugra}(S,T)+A^{non-pert}_{sugra}(S,T) 
\end{equation}
with
\begin{eqnarray}
A^{pert}_{sugra}(S,T)=\frac{1}{Q}-\frac{2 g}{3}\frac{P}{Q^2} +\frac{2 g^2}{9} \frac{P^2}{Q^3}\\
A^{non-pert}_{sugra}(S,T) =-\frac{2 g^2}{9} \sum_{cyclic} \frac{e^{3S/g}}{S^3(S-T)(S-U)}
\end{eqnarray}
with $P=\frac{1}{2}(S^2+T^2+U^2),Q=S T U$. We note something interesting. At order $k$ we expect, by dimensional analysis $A_{sugra}^{(k)}(\beta \hat S,\beta \hat T) \sim \beta^{-3-k}$. Indeed, this is the case for $k=0,1,2$. Starting from $k=3$, however, this would lead to a divergent integral over $\beta$. Interpreting $A^{non-pert}_{sugra}(S,T)$ in a distributional sense, we see obtain \footnote{For tests functions $f(\beta)=f_0+\beta f_1+\cdots$ one can explicitly check $\int_0^\infty d\beta e^{3 \beta \hat S/g} f(\beta)=-\frac{g}{3 \hat S} f(0)+O(g^2)$} 
\begin{equation}
\beta^5 A_{sugra}^{non-pert}(\beta \hat S,\beta \hat T) = \frac{2g^3}{27}\left(\frac{1}{\hat Q^2}-\frac{\hat P^3}{\hat Q^4} \right) \delta_+(\beta) +O(g^4)
\end{equation}
where the distributional expansion is understood for generic purely imaginary $\hat S, \hat T, \hat U$. We see that the dimension in $\beta$ is $-6$, but one of the dimensions is supplied by the delta function, which results in a finite Borel integral. Let us try to understand how this effect arises from the perspective of the AdS Virasoro Shapiro amplitude $A(S,T)$ and its integral representation. In our approach we have assumed that we start from an integrand $G_g(S,T;z)$, valid at finite $g$, then expand in powers of $g$, and then we integrate term by term. This leads to the curvature corrections $A^{(k)}(S,T)$. This is valid in the regions of integrations where $z$ is finite, but misses regions of integrations where $z$ is exponentially close to one of the other punctures, for example $g \log |z|^2 \sim 1$. These regions of integration have to be analysed non-perturbatively, and lead to the effect above\footnote{This is reminiscent of the tropical limit of flat-space string amplitudes, where the field-theory propagators arise from degeneration regions of the worldsheet, with $\alpha' \log|z|^2$ held fixed \cite{Tourkine:2013rda}}. 

\subsection{A toy model}

Let us illustrate this effect with a toy model. Consider the integrand
\begin{equation}
I(S,g) =\int_{|z|<1} \frac{d^2 z}{\pi} |z|^{2g-2} \exp \left[ \frac{3S}{g} \left(1-|z|^{2g/3} \right) \right],
\end{equation}
with $S<0$. At $g=0$ the integrand reduces to the usual Koba-Nielsen measure $|z|^{-2S-2}$, but we see the perturbative expansion breaks down at $g \log |z|^2 \sim 1$. To study this model exactly, let us integrate over the angle and change variables. We obtain
\begin{equation}
I(S,g) = \int_0^\infty d\rho \exp \left[-g \rho+ \frac{3S}{g}\left(1-e^{-g \rho/3} \right) \right],~~~\rho = -\log |z|^2
\end{equation}
In these variables, the integral over $|z|<1$ became an integral over an infinite "tube" parametrised by $\rho$. We can now do two things. First expand the integrand in powers of $g$ and integrate term by term
\begingroup
\small
\medmuskip=3mu
\thickmuskip=4mu
\begin{equation}
I_{pert}(S,g) = \int_0^\infty d\rho \, e^{S\rho} \exp \left[-g \left(\rho+\frac{S \rho^2}{6} \right)+ \frac{g^2 S \rho^3}{54}+\cdots \right]=-\frac{1}{S} -\frac{2g}{3 S^2} - \frac{2g^2}{9 S^3} + 0 g^3+ 0 g^4 + \cdots
\end{equation}
\endgroup
Note that the integrand has very much the same structure as the worldsheet integrand relevant for the AdS VS amplitude. Furthermore, every perturbative coefficient starting at $g^3$ vanishes. We can also integrate exactly, changing variables to $v=\frac{3}{g}(1-e^{-g \rho/3})$. We then obtain
\begin{equation}
I_{full}(S,g) = \int_0^{3/g} dv \left(1-\frac{gv}{3} \right)^2 e^{S v}=-\frac{1}{S} -\frac{2g}{3 S^2} - \frac{2g^2}{9 S^3} + \frac{2g^2}{9S^3}e^{3S/g}
\end{equation}
which reproduces the exponential structure see above. Let us see the appearance of delta functions. Considering only the exponential term we have
\begin{equation}
\beta^3 I_{non-pert}(\beta S,g) = \frac{2g^2}{9S^3}e^{3\beta S/g} = -\frac{2g^3}{27 S^4} \delta_+(\beta)+O(g^4)
\end{equation}
where we have used a distributional expansion. The exponential behaviour of the toy model can also be understood in the following way useful. Write down the integral as 
\begin{equation}
I(S,g) = \int_0^\infty d\rho G(S,g;\rho),~~~ G(S,g;\rho)=\exp \left[-g \rho+ \frac{3S}{g}\left(1-e^{-g\rho/3} \right) \right]
\end{equation}
The integrand satisfies a differential equation
\begin{equation}
(g S \partial_S +3g -3 S)G(S,g;\rho) = -3 \partial_\rho G(S,g;\rho)
\end{equation}
This differential equation is valid for finite $g$, but crucially, it could have been found from the expansion for the integrand. In finding this equation, note that having the perturbative integrand is much more powerful than having the perturbative integral. Integrating this equation, and using the boundary conditions for $G$, we obtain 
\begin{equation}
(g S \partial_S +3g -3 S)I = 3 \to I(S,g) = -\frac{1}{S} -\frac{2g}{3 S^2} - \frac{2g^2}{9 S^3} + C \frac{g^2}{S^3}e^{3S/g}
\end{equation}
Requiring regularity at $S=0$ for finite $g$ fixes $C=2/9$, and we recover the previous result for $I(S,g)$. 

\subsection{Back to the \texorpdfstring{$AdS$}{AdS} VS integrand}

Let us now return to the integrand of the AdS VS amplitude, which we have computed to order $g^3$. The question is whether we can observe the above phenomenon from the perturbative expansion we have at our disposal. The first step is to consider the limit that zooms in the relevant region, let's say around $z=0$. Write $\rho=-\log |z|^2$ and define
\begin{equation}
S = g \hat S, ~~ T = g \hat T,~~~ \rho = \frac{L}{g},
\end{equation}
we then take $g \to 0$ keeping $\hat S, \hat T, L$ fixed, with $L>0$. The measure and Koba-Nielsen factor simplify to
\begin{equation}
\frac{d^2z}{\pi}|z|^{-2S-2} |1-z|^{-2T-2} \to \frac{d\theta}{2\pi} \frac{dL}{g} e^{\hat S L}
\end{equation}
the rest of the integrand also simplifies drastically in this limit, for example
\begin{equation}
g {\cal W}_3 \to -\frac{1}{6} \hat S^2 L^3,~~g^2 {\cal W}_5 \to \frac{1}{10} \hat S^3 L^5
\end{equation}
and
\begin{equation}
g {\cal R}^{(1)} \to -\frac{L}{6}(8 \hat S L+14)-\frac{3 \hat S^2 L^2+20 \hat S L+18}{6 \hat U} \equiv g {\cal R}^{(1)}_{tube}
\end{equation}
and so on. We then return to our original variables $L =g \rho$, $\hat S=S/g$, etc and write
\begin{equation}
{\cal K}(S,U,\rho) = e^{S \rho-\frac{g}{6} S^2 \rho^3+\frac{g^2}{10} S^3 \rho^5+\cdots}\left(1+g {\cal R}^{(1)}_{tube}+g^2 {\cal R}^{(2)}_{tube}+\cdots \right)
\end{equation}
so that the contribution to the amplitude from this tube is
\begin{equation}
A_{tube~ S}(S,U)= \frac{1}{U^2} \int_0^\infty d\rho {\cal K}(S,U,\rho). 
\end{equation}
In addition, there will be of course the tube around $z=1$, but we will focus on a single tube for now. A comment is in order: note that in the tube limit all perturbative terms contribute equally. However, the expansion is still organised by powers of $g$, and we will find this useful momentarily. Given our expressions, we can compute $ {\cal K}(S,U,\rho)$ up to order $g^3$. Up to this order, we have found it satisfies a remarkable differential equation
\begin{equation}
\left[g \left(S \partial_S+U \partial_U+3 \right)-3S \right] {\cal K}(S,U,\rho) =-3 \partial_\rho {\cal J}_S(S,U,\rho),
\end{equation}
where we require the current to have the same analytic structure as the tube integrand: order by order in $g$, the current $ {\cal J}_S$ takes the form of $e^{S \rho}$ times a polynomial in $S,\rho, and 1/U$. 
We can now consider the contribution from both tubes, at $z=0$ and $z=1$. This will lead to
\begin{equation}
 {\cal H}(S,T,\rho)= \frac{{\cal K}(S,-S-T,\rho)+ {\cal K}(T,-S-T,\rho)}{U^2}
\end{equation}
which can be seen to satisfy the differential equation
\begin{equation}
 (Q+P {\cal D}_5 -{\cal D}_3 {\cal D}_4 {\cal D}_5  ){\cal H}(S,T,\rho)= -\partial_\rho{\cal J}(S,T,\rho)
\end{equation}
where ${\cal D}_n=\frac{g}{3} \left(S \partial_S+T \partial_T+n \right)$. We have verified all these statements to order $g^3$. Also, up to this order\footnote{The perturbative boundary condition at infinite is verified for $Re S,Re T<0$ before analytic continuation.}
\begin{equation}
{\cal J}(S,T,0)=1,~~~{\cal J}(S,T,\infty)=0.
\end{equation}
We will assume that both, the differential equation, as well as the boundary conditions are truth non-perturbative statements. This is of course a big assumption. With this assumption the contribution to the amplitude from the tubes
\begin{equation}
A_{tubes}(S,T)=\int_0^\infty d\rho{\cal H}(S,T,\rho). 
\end{equation}
satisfies the differential equation
\begin{equation}
 (Q+P {\cal D}_5 -{\cal D}_3 {\cal D}_4 {\cal D}_5  )A_{tubes}(S,T)=1
 \label{tubeequation}
\end{equation}
Supplementing this equation with regularity around $S,T =0$ at finite $g$, fixes the solution uniquely to $A_{sugra}(S,T)$! The special role of $g^3$ can be directly observed from (\ref{tubeequation}). Plugging a perturbative ansatz of the form $A_{tubes}(S,T)= \sum_{k=0} g^k A^{(k)}_{tubes}(S,T)$ we see that $A^{(k)}_{tubes}(S,T)=0$ for $k \geq 3$. Regularity of the solution at $S,T=0$  at finite $g$, however, forces as to add the non-perturbative piece, solution to the homogenous equation. Here the perturbative solution is understood as a formal
power series in $g$ at generic $S,T$. As discussed above, the non-perturbative completion contributes to the
distributional expansion starting at order $g^3$.

\section{Conclusions}

In this paper we have proposed a new factorised organisation of the curvature expansion of the $AdS$ Virasoro-Shapiro amplitude. One factor is universal, and involves a fully tractable bosonic model, while the other depends on the details of the theory. This factorisation reduces the maximal transcendental weight to be bootstrapped at order $k$ from $3k$ to $2k$. We exploited this simplification to determine the third curvature correction to the $AdS$ Virasoro-Shapiro amplitude on $AdS_5 \times S^5$. The resulting expression passes several non-trivial tests. Finally, we uncovered a connection between degeneration limits of the worldsheet and non-perturbative effects in the curvature expansion, which first become apparent at precisely this order. There are several directions that would be very interesting to address in the future. 

\noindent {\bf Worldsheet factorisation and universality}. Can the proposed factorisation be established directly from the pure spinor formalism (or string field theory) including quantum corrections? Are the functions ${\cal W}_k$ that we computed in this paper universal for strings scattering on different $AdS$ backgrounds with pure RR-fluxes? Can the prefactors ${\cal R}^{(k)}$ themselves be organised recursively, perhaps by identifying the worldsheet diagrams responsible for successive transcendental weights? The reduction in trascendental weight from $3k \to 2k$ which arises as a result of this factorisation suggests a systematic organisation of worldsheet perturbation theory. 

\noindent {\bf Higher curvature corrections}.  The natural next step is the computation of $A^{(4)}(S,T)$. The bosonic model already provides ${\cal W}_9$, leaving a bootstrap problem involving functions of weight at most eight. It would be interesting to understand whether additional physical input will be necessary (let's say beyond the standard list used in this paper). For example, a better understanding of which number theory structures can appear may be necessary. 

\noindent {\bf Targets for integrability}. Our result for the third order curvature correction has led to two very specific targets for integrability. The first is an analytical prediction for the structure constants of the leading Regge trajectory at arbitrary spin through order $1/\lambda^{3/2}$. The second is a conjecture for the dimensions of operators on the first subleading Regge trajectory. In particular, our conjecture - and the third curvature expansion we have found - are in tension with the analytical proposal of  \cite{Julius:2024ewf}  but it seems to agree better with the numerics.

\noindent {\bf Non-perturbative effects}. An interesting open question raised by this paper is the issue of non-perturbative effects manifest in the supergravity limit. Can the differential equation governing the degeneration regions be derived directly from the worldsheet OPE? and its boundary conditions be established independently? Are analogous non-perturbative contributions present in massive string exchanges? This raises a more general question about the non-perturbative definition of the AdS Virasoro-Shapiro amplitude at finite curvature.

\noindent {\bf Generalisations}. Since the bosonic contribution is universal, the same factorisation, with different functions ${\cal R}^{(k)}$, should be valid in different backgrounds. It would be interesting to study arbitrary external KK modes, higher point amplitudes, for which the recursive bosonic construction should be particularly useful, and more general backgrounds. Studying these cases may also provide a useful way to investigate the origin of the distributional contributions.

Ultimately, one would like to understand the AdS Virasoro-Shapiro amplitude directly from the worldsheet at finite curvature. The results of this paper suggest that two rather different regimes of the worldsheet theory are relevant to this problem. While the perturbative expansion around flat space appears to admit a remarkably simple organisation in terms of transcendental weight, its non-perturbative completion may require a detailed understanding of the worldsheet theory in degeneration limits. It would be very interesting to develop a framework in which both regimes can be treated on an equal footing.

\section*{Acknowledgements}
We would like to thank Shai Chester, Nikolay Gromov, Tobias Hansen, Julius Julius and Clement Virally for discussions on related issues. LFA is supported by the STFC grant ST/T000864/1. For the purpose of open access, the authors have applied a CC BY public copyright licence to any Author Accepted Manuscript (AAM) version arising
from this submission.

Statement on the use of AI. The ideas, arguments and writing of this paper are due to the author. OpenAI’s ChatGPT provided substantial assistance with the implementation of the bootstrap, computing higher ${\cal W}_{2k+1}$, as well as useful assistance with aspects of the analysis, consistency checks and copy-editing. The author is responsible for all the results of this paper. 

\appendix

\section{From bosonic correlators to bosonic \texorpdfstring{$AdS$}{AdS} amplitudes}
\label{app:transforms}

Let us briefly review the basic formulas of \cite{Alday:2026pij} to translate between a position space correlator and an AdS amplitude. After using Schwinger parametrisation the correlator can be written as
\begin{equation}
\Phi(P)= \int_{AdS} dX \int_0^\infty \prod_i \frac{dt_i}{t_i} t_i^{\Delta_i} L(p,X)
\end{equation}
where $p$ denotes collectively all $p_i=2t_i P_i$, the worldsheet momenta. We then use the two master identities 
\begin{eqnarray*}
\int_{AdS_{d+1}} dX e^{2 Q \cdot X} = \pi^{d/2} R^{d+1} \int_0^\infty \frac{d\beta}{\beta} \beta^{-\frac{d}{2}} e^{-\beta+R^2 Q^2/\beta}\\
\int_0^\infty \prod \frac{dt_i}{t_i} t_i^{\Delta_i}  e^{-\sum_{i<j} P_{ij} t_i t_j} = \frac{1}{2} \int [d\delta] \prod_{i<j}\Gamma[\delta_{ij}] P_{ij}^{-\delta_{ij}}
\end{eqnarray*}
with $\sum_{j \neq i} \delta_{ij}= \Delta_i$ and where we have defined $P_{ij}=-2 P_i \cdot P_j$. For the case of interest, we assume all dimensions are identical, so that $\sum_{j \neq i} \delta_{ij}= \Delta$, and we have four operators, so that there is only two independent Mellin variables, which we take to be $\delta_{12},\delta_{23}$. In terms of those we can introduce the shifted Mellin variables
\begin{equation}
s=2\left( \frac{\Delta}{3}-\delta_{12} \right),~~~t=2\left( \frac{\Delta}{3}-\delta_{23} \right)
\end{equation}
and write the correlator as
\begin{eqnarray*}
\Phi(P)={\cal N}\int [d\delta] \prod_{i<j} \Gamma[\delta_{ij}] P_{ij}^{-\delta_{ij}} \int_0^\infty\frac{d\beta}{\beta} \beta^{2\Delta-d/2}e^{-\beta}  {\cal L}\left(\frac{g \beta s}{2},\frac{g \beta t}{2} \right)
\end{eqnarray*}
We then associate $L(p,X) \to {\cal L}(S,T)$. The normalisation constant is chosen such that the contact diagram $e^{\sum p_i \cdot X}$ maps to $ {\cal L}(S,T)=1$. In practice, the terms arising in our computation are linear
combinations of monomials of the form
\begin{equation}
L(p,X)=e^{\sum_i p_i\cdot X}
\prod_i(p_i\cdot X)^{a_i}
\prod_{i<j}\left(\frac{\alpha'}{2}p_i\cdot p_j\right)^{b_{ij}}.
\end{equation}
For these monomials the map $L(p,X)\to{\cal L}(S,T)$
is purely algebraic and can be performed in two steps.
First, using the two master identities above, we obtain
the corresponding Mellin amplitude
\begin{equation}
\begin{aligned}
M(s,t)={}
\prod_i(-1)^{a_i}
\left(\Delta+\sum_{j\neq i}b_{ij}\right)_{a_i}
\times
(-g)^{\sum_{i<j}b_{ij}}
\left(2\Delta-\frac d2\right)_{\sum_{i<j}b_{ij}}
\prod_{i<j}(\delta_{ij})_{b_{ij}},
\end{aligned}
\end{equation}
where $(x)_n$ denotes the Pochhammer symbol, $b_{ij}=b_{ji}$
and
\begin{equation}
\delta_{12}=\delta_{34}=\frac{\Delta}{3}-\frac{s}{2},
\qquad
\delta_{23}=\delta_{14}=\frac{\Delta}{3}-\frac{t}{2},
\qquad
\delta_{13}=\delta_{24}=\frac{\Delta}{3}+\frac{s+t}{2}.
\end{equation}
The resulting expression is a polynomial in $s,t$.
Second, the corresponding AdS amplitude ${\cal L}(S,T)$
is obtained by applying the following replacement to
each monomial in this polynomial
\begin{equation}
s^m t^n\quad\longrightarrow\quad
\frac{(2/g)^{m+n}}
{\left(2\Delta-\frac d2\right)_{m+n}}S^m T^n,
\end{equation}
as follows immediately from the Borel transform. Let us illustrate this procedure by recovering the
Koba--Nielsen factor. At leading order, Wick contractions
give
\begin{equation}
L(p,X)=e^{\sum_i p_i\cdot X}
\exp\left(-\frac{\alpha'}{2}\sum_{i<j}
p_i\cdot p_j\log|z_i-z_j|^2\right)+O(g).
\end{equation}
Expanding the exponential, we encounter precisely the
monomials considered above, with $a_i=0$. At leading
order in $g$ we only need to retain the highest degree
term in each Pochhammer symbol $(\delta_{ij})_{b_{ij}}$,
since lower powers of the Mellin variables lead to higher
powers of $g$ upon performing the second step. We thus have
\begin{equation}
\begin{aligned}
e^{\sum_i p_i\cdot X}
\prod_{i<j}\left(\frac{\alpha'}{2}p_i\cdot p_j\right)^{b_{ij}}
\quad\longrightarrow\quad&
\left(\frac{g}{2}\right)^{\sum_{i<j}b_{ij}}
\left(2\Delta-\frac d2\right)_{\sum_{i<j}b_{ij}}\\
&\times s^{b_{12}+b_{34}}
t^{b_{23}+b_{14}}u^{b_{13}+b_{24}},
\end{aligned}
\end{equation}
where $u=-s-t$. Applying the second replacement, both
the powers of $g/2$ and the remaining Pochhammer symbol
cancel precisely, leading to
\begin{equation}
e^{\sum_i p_i\cdot X}
\prod_{i<j}\left(\frac{\alpha'}{2}p_i\cdot p_j\right)^{b_{ij}}
\quad\longrightarrow\quad
\prod_{i<j}S_{ij}^{b_{ij}}+O(g),
\end{equation}
where $S_{12}=S_{34}=S$, $S_{23}=S_{14}=T$ and
$S_{13}=S_{24}=U$. Resumming the exponential we immediately
recover the Koba--Nielsen factor
\begin{equation}
{\cal L}(S,T)=
\prod_{i<j}|z_i-z_j|^{-2S_{ij}}+O(g)
=|z|^{-2S}|1-z|^{-2T}+O(g),
\end{equation}
where in the last equality we have set the worldsheet
punctures to $(0,z,1,\infty)$ and used $S+T+U=0$.
Notice that the subleading terms in the Pochhammer
symbols give rise to non-trivial curvature corrections
even for the free Wick contractions.

\section{A recursive solution for the bosonic amplitude.}
\label{app:saddle}

Consider the exponentials in (\ref{layerpre}) and use $X(z) = X \sqrt{1+g \xi(z)^2}+\sqrt{\alpha'} \xi(z)$ to write
\begin{equation}
e^{p_i \cdot X(z_i)} = e^{p_i \cdot X}  e^{\sqrt{\alpha'} p_i \cdot \xi(z_i)}  e^{p_i \cdot X \left(\sqrt{1+g \xi^2}-1 \right)}.
\end{equation}
At a fixed bulk point $X$, we define the tangent momentum $p^\top_i=p_i+ \frac{p_i \cdot X}{R^2} X$, such that $p^\top_i \cdot X=0$. The constraint $\xi(z) \cdot X=0$  implies $p_i \cdot \xi(z_i) = p_i^\top \cdot \xi(z_i)$, so we can write
\begin{equation}
e^{p_i \cdot X(z_i)} = e^{p_i \cdot X}  e^{\sqrt{\alpha'}  p_i^\top \cdot \xi(z_i)}  e^{p_i \cdot X \left(\sqrt{1+g \xi^2}-1 \right)}.
\end{equation}
Furthermore, we denote the combined bulk and puncture interaction by
\begin{equation*}
{\cal V}_g[\xi]= \frac{g}{\pi} \int d^2u \frac{(\xi \cdot \partial \xi)(\xi \cdot \bar \partial \xi)}{1+g \xi^2}+\sum_i p_i \cdot X \left(\sqrt{1+g \xi(z_i)^2}-1 \right).
\end{equation*}
The solution to the free sourced equations of motion is
\begin{eqnarray}
\xi_0(u) = -\frac{\sqrt{\alpha'}}{2}\sum_i p_i^\top \log |u-z_i|^2.
\end{eqnarray}
We will now look for a recursive solution such that $\xi_g= \xi_0+ O(g)$. The solution can be implicitly defined as
\begin{equation}
\xi^A_g(u) = \xi^A_0(u) - \frac{1}{2} \int d^2 v \log|u-v|^2 \left. \frac{\delta {\cal V}_g}{\delta \xi_A(v)} \right|_{\xi=\xi_g}
\end{equation}
Computing the variation $\frac{\delta {\cal V}_g}{\delta \xi_A(v)} $ we arrive to the following integral equation 
\begin{equation}
\begin{aligned}
\xi_g(u)
={}\xi_0(u)
+\frac{g}{\pi}\int d^2v\,
\log|u-v|^2\,\xi_g(v) \left[
\partial\xi_g\cdot\bar\partial\xi_g
 - \frac{
g(\xi_g\cdot\partial\xi_g)
 (\xi_g\cdot\bar\partial\xi_g)
}{
1+g\xi_g^2
}
\right]_{\!v}
\\
-\frac{g}{2}\sum_i
\xi_{g,i}
\left[
\sqrt{\alpha'}\,p_i^\top\cdot\xi_{g,i}
+(p_i\cdot X)\sqrt{1+g\xi_{g,i}^2}
\right]
\log|u-z_i|^2 .
\end{aligned}
\end{equation}
where $\xi_{g,i}=\lim_{u \to z_i} \xi_g(u)$ substracting the singular logarithmic terms and keeping the regular part \footnote{The limit is taken such that $\log|\epsilon|^2=0$ with $\epsilon=u-z_i$. This is the same prescription as the one used by \cite{Vanhove:2018elu} for single-valued integrals.}.  From this integral equation we can compute $\xi_g(u)$ order by order. For example, at order $g$ we obtain
\begin{equation}
\xi_g(u) = \xi_0(u)+ g \xi_1(u)+ \cdots
\end{equation}
with 
\begingroup
\small
\medmuskip=3mu
\thickmuskip=4mu
\begin{equation}
\begin{aligned}
\xi_1(u)
={}
\int \frac{d^2v}{\pi}\,\log|u-v|^2\,
\xi_0(v)\,
\bigl(\partial\xi_0\cdot\bar\partial\xi_0\bigr)(v)
-\frac{1}{2}\sum_i
\xi_{0,i}
\left[
\sqrt{\alpha'}\,p_i^\top\cdot\xi_{0,i}
+p_i\cdot X
\right]
\log|u-z_i|^2 .
\end{aligned}
\end{equation}
\endgroup
The integrals can be solved in terms of SVMPLs. Given a solution  $\xi_g(u)$ we then obtain $L(p,X)$ by plugging it into the original action plus sources
\begin{equation}
\log L_{saddle}(p,X)
=
\sum \limits_i p_i\cdot X
-\frac{\alpha'}{2}\sum \limits_{i<j}
p_i^\top\cdot p_j^\top\,
\log|z_i-z_j|^2
+\mathcal V_g[\xi_g]
-S_0[\xi_g-\xi_0].
\end{equation}
With this procedure, together with the map in appendix \ref{app:transforms} we can then compute ${\cal W}_3,\allowbreak {\cal W}_5,\allowbreak{\cal W}_7, \cdots$. ${\cal W}_3$ is given in the text. An important comment is in order. The saddle point computation performed here receives corrections, but these corrections do not affect the highest transcendental weight of $\log G_{bos}(S,T;z)$ at each order, determined by  ${\cal W}_{2k+1}$.

\bibliographystyle{JHEP}
\bibliography{R3_refs}
\end{document}